\documentclass[aps,prl,reprint,superscriptaddress,10pt,notitlepage]{revtex4-2}
\usepackage[utf8]{inputenc}
\usepackage{graphicx}
\usepackage{caption}
\usepackage[title]{appendix}
\usepackage{xcolor}
\usepackage{gensymb}
\usepackage{comment}
\usepackage{amsmath}
\usepackage{float}
\usepackage{hyperref}
\usepackage{chemformula}

\usepackage[normalem]{ulem} %TL for \sout; remove for final upload.

\newcommand{\tl}[1]{{\color{cyan} #1}}

\newcommand{\mxc}{\mathrm{xc}}

\begin{document}

\author{Rohan Maniar}
\thanks{These authors contributed equally to this letter.}
\email{Contact author: rmaniar@tulane.edu}
%\email[These authors contributed equally to this work; Contact author: ]{rmaniar@tulane.edu}
\author{Chandra Shahi}
\author{Jianwei Sun}
\author{John P. Perdew}
\affiliation{
Department of Physics and Engineering Physics, Tulane University, New Orleans, Louisiana 70118, USA}
\author{Timo Lebeda}
\thanks{These authors contributed equally to this letter.}
\email{Contact author: tl681@cam.ac.uk}
%\email[These authors contributed equally to this work; Contact author: ]{tl681@cam.ac.uk}
%\affiliation{
%Department of Physics and Engineering Physics, Tulane University, New Orleans, Louisiana 70118, USA}
\affiliation{
Yusuf Hamied Department of Chemistry,
University of Cambridge, Cambridge CB2 1EW, UK}
%\affiliation{\tl{@John: Do you think I should add the Tulane affiliation for me as well? I initiated the project with Rohan there but performed all calculations for the final paper in Cambridge.}}
%\date{\today}

\title{%Restoring Spin Balance in Meta-Generalized Gradient Approximations: \\
%A Construction Principle for Accurate Magnetism \\
%\tl{or, to emphasize the universality of spin balance as a construction principle,}\\
Spin Balance as a Construction Principle for Accurate Magnetism
\\
in Density Functional Theory
%or \\
%Improved Magnetism in Meta-Generalized Gradient Approximations
}

\begin{abstract}
Describing both itinerant and localized electrons is challenging in density functional theory. While more nonlocal exchange can improve the description of localized electrons, it overestimates magnetism in itinerant-electron metals. We identify spin balance as a new construction principle for density functional approximations: While large corrections to generalized gradient approximations (GGAs) are needed for the exchange energy of spin polarization, these large corrections should tend to cancel out of the exchange-correlation energy of spin-polarization wherever correlation is not negligible in comparison with exchange. We implement this construction principle in a simple and improvable correction to a density functional approximation. %\tl{to a density functional approximation} \textcolor{red}{that can be applied to existing density functional approximations} \tl{I would not state ``can be applied to existing DFAs'', since this sounds like it would be easily applicable to any existing DFA. However, the current version only works for semilocal DFAs. For hybrids, we would have to think about how to approximate $e_{\mathrm{x}}^{\mathrm{EXX}}(\left[n/2,n/2 \right] ; \textbf r)$}.\rohan{Agreed} 
Applied to the r$^2$SCAN and LAK meta-GGAs, this correction substantially reduces their overmagnetization of metals while largely preserving their performance for localized electrons and improving the description of spin-polarized molecules. Spin balance could also be useful for hybrid density functionals.

\end{abstract}
{\let\newpage\relax\maketitle}

Density functional theory \cite{hohenberg1964inhomogeneous,kohn1965self} has become the workhorse for modern electronic structure theory and computational materials design due to its favorable balance between accuracy and computational cost. A remaining challenge for DFT is the accurate description of magnetism, in particular when both itinerant and localized magnetism are important \cite{fu2018applicability,fernandes2022iron,teng2023magnetism,chen2024competing,csacsiouglu2025itinerant,sokolovskiy2023meta}.
%The computationally most efficient density functional approximations, 
On the one hand, the simplest density functional approximations (DFAs), the local (spin-)density approximation (LSDA) \cite{kohn1965self,vonBarth1972a} and the generalized gradient approximation (GGA) \cite{perdew1996generalized}, provide a good description of itinerant electrons \cite{bagno1989ground,barbiellini1990effects,leung1991ground,zupan1998pressure}, but their description of localized electrons is limited to thermodynamic properties \cite{terakura1984band,grioni1989unoccupied,ching1989ground,leung1991ground,bredow2000effect}. On the other hand, hybrid functionals can provide a more accurate description of localized electrons by including a fraction of exact (Hartree-Fock) exchange \cite{towler1994ab,bredow2000effect,rivero2009description,engel2009insulating,heinemann2013band,liu2020assessing,gopidi2026reducing}. However, increasing the amount of exact exchange -- and thus the nonlocality of exchange -- at the same time enhances spin-splittings and progressively overestimates the magnetism in itinerant-electron metals \cite{kotani1998optimized,paier2006screened,tran2012application}. In addition, since (long-range) exact exchange is problematic for metallic systems \cite{gao2016applicability} and computationally demanding in materials, the use of hybrids in materials is often limited to screened hybrids \cite{hse03,HSE06} and small unit cells.

Between GGAs and hybrids, meta-generalized gradient approximations (meta-GGAs) \cite{sun2015strongly,furness2020accurate,lebeda2024balancing} offer a favorable combination of overall accuracy \cite{tran2016rungs,sun2016accurate}, almost GGA-level computational efficiency, and access to significant nonlocality \cite{aschebrock2019ultranonlocality,aschebrock2023exact,lebeda2025meta,bazantes2026rationalizing}. Here, we consider meta-GGAs of the form
\begin{equation}
    E_{\mathrm{xc}}[n_{\uparrow},n_{\downarrow}] = \int d^{3}r  \ e_{\mathrm{xc}}([n_{\uparrow},n_{\downarrow}] ; \mathbf{r}) ,
\label{Exchange-correlation form}
\end{equation}
where the exchange-correlation (xc) energy density $e_{\mathrm{xc}}([n_{\uparrow},n_{\downarrow}]; \mathbf{r})$ depends on the spin-resolved electron density $n_{\sigma}(\mathbf{r})$, its gradient $\nabla n_{\sigma}(\mathbf{r})$, and the non-negative kinetic energy density $\tau_{\sigma}(\mathbf{r}) = \frac12 \sum_{i,\mathrm{occ.}} |\nabla \psi_{i\sigma}(\textbf r)|^2$. Here, $\psi_{i\sigma}(\mathbf{r})$ are the Kohn-Sham orbitals \cite{kohn1965self} and $\sigma=\uparrow,\downarrow$ denotes the spin.

Promising starting points to achieve accuracy for both localized and itinerant electrons are strongly constrained meta-GGAs such as the regularized-restored Strongly Constrained and Appropriately Normed (r$^{2}$SCAN) \cite{furness2020accurate}, and the Lebeda-Aschebrock-Kümmel (LAK) \cite{lebeda2024balancing,lebeda2025meta} meta-GGA. In contrast to early meta-GGAs whose performance for magnetism remains close to that of GGAs \cite{sun2011self} because they stayed close to the GGA form \cite{tao2003climbing}, these strongly constrained meta-GGAs possess a significant $\tau$ dependence, giving them access to a qualitatively and often quantitatively correct description of localized electrons \cite{swathilakshmi2023performance,zhang2025advances,giri2025isostructural,bae2026koopmans}. In addition, their nonempirical design -- based on satisfying as many exact constraints as possible \cite{sun2015strongly,kaplan2023predictive,lebeda2024balancing} and determining free parameters by appropriate norms \cite{sun2015strongly} and physically derived construction principles \cite{lebeda2024balancing,lebeda2025meta} -- provides them transferable accuracy across a wide range of bonding environments \cite{sun2013density,sun2016accurate,lebeda2025meta} and makes them increasingly popular for materials design \cite{kingsbury2022performance,kothakonda2022testing,swathilakshmi2023performance,kim2024data,horton2025accelerated}.

Unfortunately, the $\tau$ dependence presents a trade-off between two opposing effects. On the one hand, a significant dependence on $\tau$ enables a more accurate description of ultranonlocal properties, including band gaps \cite{tran2017importance,aschebrock2019ultranonlocality,lebeda2023right} that in an ungeneralized Kohn-Sham scheme are related to the derivative discontinuity \cite{perdew1982density,aschebrock2023exact}, and reduces self-interaction errors \cite{zhang2025advances,zhang2020symmetry}. This leads to an improved description of localized electrons. On the other hand, an enhanced dependence on $\tau$ was found to undesirably enhance spin-splitting in some cases \cite{fu2019density,mejia2019analysis,tran2020shortcomings}, leading to overestimated magnetic moments in itinerant-electron metals \cite{isaacs2018performance,ekholm2018assessing,fu2018applicability,romero2018one,buchelnikov2019correlation,shepard2019first}.

Taking this trade-off into account, there have been earlier attempts to make strongly constrained meta-GGAs reliable for itinerant electrons as well \cite{mejia2017deorbitalization,mejia2020meta,kaplan2022laplacian,desmarais2025meta,francisco2025removing,zhang2026electron}.
%\sout{To make strongly constrained meta-GGAs reliable for itinerant electrons as well, there have been earlier attempts to cure their overmagnetization problem \cite{mejia2017deorbitalization,mejia2020meta,kaplan2022laplacian,desmarais2025meta,francisco2025removing,zhang2026electron}.}
One notable approach is deorbitalization, which refers to replacing the kinetic energy density $\tau_\sigma(\textbf r)$ by a dependence on the Laplacian of the density $\nabla^2 n_\sigma(\textbf r)$ \cite{mejia2017deorbitalization}. 
Deorbitalization can reduce magnetic moments while maintaining comparable accuracy for many energy-related properties of solids \cite{mejia2020meta,kaplan2022laplacian,francisco2026performance}.
%Additionally, while inclusion of the density Laplacian can, in principle, reduce computational cost \cite{mejia2020meta}, it often introduces numerical instabilities and necessitates additional self-consistent cycles, thereby limiting its practical computational advantage \cite{kaplan2022laplacian,francisco2025removing,francisco2026performance}.
More recently, by imposing invariance under U(1)$\times$SU(2) gauge transformations in spin-current-DFT \cite{pittalis2017u}, a ``made magnetic'' version of SCAN (mSCAN) was introduced that yields significantly reduced magnetic moments while restoring SCAN in unpolarized systems \cite{desmarais2025meta}.

However, both approaches achieve smaller moments by reducing the dependence on $\tau$ in a way that removes their ability to identify one-electron regions, leading to a violation of exact constraints, and lowering their accuracy for localized electrons. In addition, deorbitalization comes at the price of significantly reducing \mbox{(ultra-)}nonlocality, leading to enhanced self-interaction errors and smaller band gaps even in spin-unpolarized systems \cite{kaplan2022laplacian,francisco2026performance}. We find that mSCAN \cite{desmarais2025meta} deteriorates the description of spin-polarized molecules (see Tab.~\ref{GMTKN55 subsets}).

%Nevertheless, the improvement for itinerant electrons with (the collinear version of) mSCAN -- whose main difference to SCAN is a modified dependence on the kinetic energy density in spin-polarized systems -- indicates that the overmagnetization problem of strongly constrained meta-GGAs may originate not from their inclusion of the kinetic energy density per se, but rather from the specific form of its spin dependence.

In this Letter, we aim to improve DFAs for magnetism while maintaining all exact constraints. To find a construction principle for accurate magnetism, we note that a nonlocal correlation from the random phase approximation (using a static approximation to obtain the potential) balances even the large excessive spin splitting of pure exact exchange in metals \cite{kotani1998optimized}.
%This suggests that in the (unknown) exact density functional, there is a spin balance between exchange and correlation in metallic systems. \textcolor{red}{An alternative:
This suggests that in the (unknown) exact density functional, the spin-dependence of the exchange is balanced by that of the correlation in metallic systems.

%Just as for an increasing admixture of exact exchange in hybrid functionals, the increased nonlocality introduced through a pronounced dependence on $\tau$ leads to enhanced spin-splitting in the exchange part of meta-GGAs.
%In the exact functional, the correlation part restores the balanced description of spin \cite{kotani1998optimized}.
In LSDA, GGAs, and early meta-GGAs, this spin balance is approximately satisfied, but for the wrong reason: The nonlocality of the exchange spin dependence is suppressed. In contrast, hybrids and strongly-constrained meta-GGAs with a pronounced $\tau$ dependence have a more correct spin dependence of the exchange part.
For hybrids, this is clear from including exact exchange. In meta-GGAs, the exact exchange spin-scaling relation \cite{oliver1979spin} guarantees this when the exchange part is accurate for spin-unpolarized systems. Strongly constrained meta-GGAs like r$^2$SCAN and LAK fall into this category because their exchange is guided by
%\sout{\textcolor{red}{fitting to}}
exact constraints and spin-unpolarized appropriate norms. Unfortunately, there is no analogous spin-scaling relation for the correlation energy, and appropriate norms with fractional spin polarization are lacking.
We therefore propose that the overestimation of itinerant-electron magnetism in metals by nonlocal DFAs originates in their correlation part, which lacks a pronounced spin dependence to balance the exchange contribution.
%This leads to the violation of xc spin balance.

However, correlation must not balance the spin dependence of exchange globally,
%xc spin balance can not be a global property of the exact functional,
since exchange-like spin scaling becomes exact for $E_\mxc$ in the high-density limit and in one-electron regions.
%Consequently, we propose that
Instead, a balanced spin dependence of the xc energy should only be present when the relative contribution of correlation is significant, e.g., in the low-density limit or the gradient corrections for a slowly-varying density \cite{wang1991spin,perdew1992accurate}.
This local xc spin balance is what we propose as a construction principle for accurate magnetism in DFT.

To test this hypothesis, we introduce a simple magnetism correction that incorporates xc spin balance into existing \mbox{(ultra-)}nonlocal DFAs without violating exact constraints. This correction, when applied to r$^2$SCAN and LAK, leads to a generally improved description of spin polarization in both molecules and solids.
%To test this hypothesis,
%we introduce the magnetism correction (mc), a general framework to include the construction principle of xc spin balance in (ultra-)nonlocal DFAs
%, such as meta-GGAs with pronounced dependence on the kinetic energy density or hybrid functionals,
%by systematically correcting the spin dependence of their correlation part.
%More precisely, it interpolates between xc spin balance when correlation is significant and exchange spin scaling when exchange dominates over correlation.
%ROHAN: THIS MAY BE A LINE TO AVOID TO SAVE WORDS: The magnetic correction is designed such that it retains all 17 established constraints at the meta-GGA level and recovers the parent functional in the spin-unpolarized limit.
%Thus, it can be readily applied to nonempirical meta-GGAs while retaining their accuracy for spin-unpolarized systems and their established transferability.
%We show that imposing xc spin balance on r$^2$SCAN and LAK leads to a generally improved description of spin polarization in both molecules and solids.

% End of Intorduction

Central to the magnetism correction is the excess xc energy density due to spin polarization, which we call the xc magnetization energy density $e_{\mathrm{xc,~mag.}} ([n_\uparrow,n_\downarrow] ; \mathbf{r})$:
\begin{equation}
\label{Magnetization energy density form}
%\begin{split}
    e_{\mathrm{xc}}([n_\uparrow,n_\downarrow] ; \mathbf{r}) = 
    e_{\mathrm{xc}}(\left[\frac{n}{2},\frac{n}{2} \right] ; \mathbf{r})
    + e_{\mathrm{xc,mag.}} ([n_\uparrow,n_\downarrow] ; \mathbf{r})~.
%\end{split}
\end{equation}

Here, $e_{\mathrm{xc}}([n_\uparrow,n_\downarrow] ; \mathbf{r})$ is the usual xc energy density that depends on the spin-polarized densities $n_\uparrow$ and $n_\downarrow$, whereas $e_{\mathrm{xc}}(\left[\frac{n}{2},\frac{n}{2} \right] ; \mathbf{r})$ is the xc energy density of a spin unpolarized system with the same total density $n=n_\uparrow + n_\downarrow$.
%, see Supplemental Material \cite{supplemental}.
$e_\mathrm{xc,mag.}$ vanishes for any spin-unpolarized system and is a local measure of how much a DFA energetically favors spin polarization and larger magnetic moments. Thus, a better approximation to the exact $e_\mathrm{xc,mag.}$ translates into a more accurate description of magnetism.

Hereafter, the unstated arguments of energy densities will be $[n_\uparrow,n_\downarrow ];\mathbf{r}$.
To find a good approximation to the exact $e_\mathrm{xc,mag.}$, we first note that its exchange contribution $e_\mathrm{x,mag.}$ is usually well-approximated by imposing the exact exchange spin scaling relation. Nonlocal DFAs with a meta-GGA level correlation usually satisfy the exact limit $e_\mathrm{xc,mag.}=e_\mathrm{x,mag.}$ in the high-density limit and in the one-electron limit. However, to balance the exchange contribution to $e_\mathrm{xc,mag.}$ of nonlocal exchange in metals, typical nonlocal DFAs need an exchange-like correction $\delta e_\mathrm{c,mag.}^\mathrm{DFA}$ to the correlation magnetization energy density. As noted above, this correction should only be present when the relative contribution of correlation is significant. Consequently, the magnetism correction must restore spin balance in the latter limit, vanish in the former (where exchange dominates correlation, as for high densities and one-electron densities), and interpolate smoothly between the two.

First, we discuss the interpolation, assuming we already have an approximation to the needed additive correction $\delta e_\mathrm{c,mag.}^\mathrm{DFA}$. To retain exchange-like spin scaling for $E_\mxc$ when exchange dominates over correlation, the interpolation must make the correction vanish if the absolute value of $v=\delta e_\mathrm{c,mag.}^\mathrm{DFA} / e_\mathrm{c}^\mathrm{DFA}$%\to\infty$
tends to infinity. This is also required to preserve all of the parent DFA's exact constraints, specifically zero correlation in one-electron regions \cite{perdew1981self} and the correct uniform density scaling to the high-density limit \cite{levy1991density,gorling1992requirements}. This suggests the following interpolation for a spin-balanced DFA:
\begin{equation} \label{sb-DFA xc}
%\begin{split}
e_\mathrm{xc}^\mathrm{sb-DFA}
%&= e_\mathrm{x}^\mathrm{DFA} + e_\mathrm{c}^\mathrm{DFA} + \frac{\delta_\mathrm{mc}}{1+ c_v v^{2}} \\
%&
= e_\mathrm{x}^\mathrm{DFA} + e_\mathrm{c}^\mathrm{DFA} \Big[ 1 + \frac{v}{1+ c_v v^{2}} \Big]~.
%\end{split}
\end{equation}
Equation \eqref{sb-DFA xc} with a different $v$ was proposed for a different purpose in Ref.~\onlinecite{maniar2026effect}.
%\sout{Here, $c_v\geq0.25$ controls the strength of the correction: a larger $c_v$ corresponds to stronger damping and a smaller correction. The lower bound on $c_v$ is required to ensure nonpositivity of the correlation energy.}
To ensure nonpositivity of the correlation energy, the interpolation parameter must satisfy $c_v\geq0.25$.

\begin{comment}
The simplest appropriate norm for restoring a balanced treatment of spin in metals is the spin-polarized uniform electron gas, a rare case where highly accurate reference data for the xc magnetization energy density is available \cite{perdew1992accurate}.
%In fact, the popular parametrizations of the correlation part of LSDA by Volko, Wilk, and Nusair \cite{vosko1980accurate} and by Perdew and Wang \cite{perdew1992accurate} are designed to recover the highly accurate Quantum Monte Carlo data by Ceperley and Alder \cite{ceperley1980ground}.
Thus, the xc magnetization energy density of the uniform electron gas, $\Delta_{\mathrm{xc}}^{\mathrm{LSDA}}$, can provide a reasonable starting point for approximating the exact xc magnetization energy density.
This suggests the following correction to the correlation energy density of a given DFA:
\begin{equation} \label{eq:delta_mc def.}
    \delta e_{\mathrm{c,mag.}} (\textbf r) = e_\mathrm{x,mag.}^{\mathrm{PBE}} (\textbf r) - e_\mathrm{x,mag.}^{\mathrm{DFA}} (\textbf r)~.
\end{equation}

\end{comment}

Next, we turn to the magnetism correction in metals, $\delta e_\mathrm{c,mag.}^\mathrm{DFA}$. As noted above, correlation should balance the spin dependence of nonlocal exchange in metals. Because the Perdew-Burke-Ernzerhof (PBE) GGA generally provides a good description of itinerant-electron magnetism in metals \cite{zupan1998pressure}, we consider $e_\mathrm{xc,mag.}^\mathrm{PBE}$ a reasonable approximation to the exact $e_\mathrm{xc,mag.}$ in metals. This suggests the following correction:
%$\delta e_{\mathrm{c,mag.}}$: %in \textcolor{red}{regions where spin-balance is required} \tl{Maybe we can just say ``This suggests the following correction $\delta e_{\mathrm{c,mag.}}$'', since the region of application (metals) is sufficiently mentioned in this paragraph.} \rohan{Agreed}:
\begin{equation} \label{eq:delta_mc def.}
    \delta e_\mathrm{c,mag.}^\mathrm{DFA} (\textbf r) = e_\mathrm{x,mag.}^{\mathrm{PBE}} (\textbf r) - e_\mathrm{x,mag.}^{\mathrm{DFA}} (\textbf r)~.
\end{equation}

%Since, in DFAs without spin balance, the exchange part largely determines magnetic properties, with only a minor correlation contribution \cite{tran2020shortcomings}, we approximately have $e_\mathrm{c,mag.}^\mathrm{DFA} \approx e_\mathrm{c,mag.}^{\mathrm{PBE}}$ and $e_\mathrm{xc,mag.}^\mathrm{DFA} + \delta e_\mathrm{c,mag.}^\mathrm{DFA} \approx e_\mathrm{xc,mag.}^{\mathrm{PBE}}$.

%\rohan{\textbf{TRYING TO SAVE FEW WORDS TO MAKE THINGS WITHIN 5 PAGES. I THINK WE ARE CLOSE}}
In practice, during a spin-polarized calculation, the Kohn–Sham orbitals corresponding to $[n_{\uparrow}$,$n_{\downarrow}]$ are generally different from those needed to evaluate $e_{\mathrm{x}}^{\mathrm{DFA}}(\left[n/2,n/2 \right] ; \textbf r)$ in $e_\mathrm{x,mag.}^{\mathrm{DFA}}(\textbf r)$.
%for hybrids and ($\tau$-dependent) meta-GGAs.
%, i.e., $\psi_{i\sigma}[n_\uparrow,n_\downarrow] \neq \psi_{i\sigma}[n/2,n/2]$.
While the latter can in principle be obtained via inversion of the Kohn-Sham potential, in this work we resort to approximating $\tau([\frac{n}{2}, \frac{n}{2}]; \textbf{r})$ in Eq.~\eqref{Magnetization energy density form} in terms of $\tau([n_\uparrow,n_\downarrow]; \textbf{r})$.
 \begin{comment}
 by
\begin{equation}
    \tau\left[\frac{n}{2}, \frac{n}{2}\right] \approx \tau[n_\uparrow,n_\downarrow] - f(\alpha) \tau^\mathrm{unif}\left[\frac{n}{2}, \frac{n}{2}\right] (2d_s(\zeta) - 2)~.
\end{equation}
\end{comment}
This approximation should satisfy the following exact conditions:
(1) $\tau([\frac{n}{2}, \frac{n}{2}]; \textbf{r}) \geq \tau^\mathrm{W}([n]; \textbf{r})$,
(2) $\tau([\frac{n}{2}, \frac{n}{2}]; \textbf{r}) \to \tau^\mathrm{W}([n]; \textbf{r}) $ in single-orbital regions,
(3) $\tau([\frac{n}{2}, \frac{n}{2}]; \textbf{r}) \to \tau^\mathrm{unif}([\frac{n}{2}, \frac{n}{2}]; \textbf{r})$ for a uniform electron gas, and
(4) the contributions to the gradient expansion of $\tau([\frac{n}{2}, \frac{n}{2}]; \textbf{r})$ are independent of the relative spin polarization (when neglecting its gradient).
\begin{comment}
\begin{enumerate}
    \item $\tau([\frac{n}{2}, \frac{n}{2}]; \textbf{r}) \geq \tau^\mathrm{W}([n]; \textbf{r})$
    \item $\tau([\frac{n}{2}, \frac{n}{2}]; \textbf{r}) \to \tau^\mathrm{W}([n]; \textbf{r}) $ in single-orbital regions
    \item $\tau([\frac{n}{2}, \frac{n}{2}]; \textbf{r}) \to \tau^\mathrm{unif}([\frac{n}{2}, \frac{n}{2}]; \textbf{r})$ for a uniform electron gas
    \item The contributions to the gradient expansion of the kinetic energy density in the slowly varying density limit beyond $\tau^\mathrm{unif}([\frac{n}{2}, \frac{n}{2}]; \textbf{r})$ are independent of the relative spin polarization \cite{furness2022construction}.
\end{enumerate}
\end{comment}
Here, $\tau^\mathrm{W}[n] = \vert\nabla n\vert^2/8n $ is the von Weizs\"acker kinetic energy density and $\tau^\mathrm{unif}[n_\uparrow,n_\downarrow] = \sum_\sigma (3/10)(6\pi^2)^{2/3} n_\sigma^{5/3} $ is the kinetic energy density of a uniform electron gas.
The details on our approximation to $\tau([\frac{n}{2}, \frac{n}{2}]; \textbf{r})$ are given in the Supplemental Material \cite{supplemental,furness2022construction}.
%$\psi_{i\sigma}[n/2,n/2]\approx\psi_{i\sigma}[n_\uparrow,n_\downarrow]$.

\begin{comment}
\tl{This equation is not needed anymore.}
This magnetization correction, when added as is to the xc energy density $e_\mxc^\mathrm{DFA}$, yields
\begin{equation} \label{eq:sb-DFA}
\begin{split}
    e_\mxc^\mathrm{mc} (\textbf r) &= e_\mxc^\mathrm{DFA} (\textbf r) + \delta e_{\mathrm{c,mag.}} (\textbf r) \\
    &= e_\mxc^\mathrm{DFA,~unpol.} (\textbf r) + e_\mathrm{x,mag.}^{\mathrm{PBE}} (\textbf r) + e_\mathrm{c,mag.}^\mathrm{DFA} (\textbf r)~.
\end{split}
\end{equation}
\end{comment}

% Start of Results section

Because of their established accuracy in spin-unpolarized cases, we impose xc spin balance on the meta-GGAs r$^2$SCAN and LAK, 
%apply the magnetic correction
%magnetism-correction framework
resulting in sb-r$^2$SCAN and sb-LAK.
As detailed in the Supplemental Material \cite{supplemental,perdew2014gedanken,chan1999optimized,lewin2022improved,tao2008nonempirical,perdew2026is}, sb-r$^2$SCAN and sb-LAK satisfy all exact constraints that r$^2$SCAN and LAK satisfy.
%\sout{Beyond the additional construction principle of spin balance, sb-r$^2$SCAN and sb-LAK satisfy all exact constraints that r$^2$SCAN and LAK satisfy, as we detail in the Supplemental Material \cite{supplemental,perdew2014gedanken,chan1999optimized,lewin2022improved,tao2008nonempirical,perdew2026is}.}

We determine the interpolation parameter $c_v$ in Eq.~\eqref{sb-DFA xc} by minimizing the mean absolute percentage error for the atomization energies of \ch{N2} and \ch{P2}, since \ch{N} and \ch{P} are spherically symmetric atoms that probe the full range of the spin polarization. This yields $c_v=90$ for sb-r$^2$SCAN and $c_v=40$ for sb-LAK.
A smaller $c_v$ in sb-LAK is in line with LAK's more pronounced $\tau$ dependence.

We note that atomization energies are generally not ideal for calibrating general-purpose DFAs \cite{perdew2016density}, and
research towards more suitable norms with partial spin polarization is ongoing.
%that the development of more suitable norms with partial spin polarization, such as spin-polarized jellium spheres \cite{ballone1992energies}, is ongoing.
However, as we show in the Supplemental Material \cite{supplemental}, the magnetic moments of metals depend only very weakly on $c_v$, changing by less than 1\% when $c_v$ is varied by 10. Consequently, any reasonable variation of $c_v$ does not alter the overall improvement provided by imposing spin balance.

To benchmark the effect of imposing spin balance on molecular and solid state properties, we implemented sb-r$^2$SCAN and sb-LAK in development versions of \textsc{adf} \cite{adf2023.1mod,ADF_general}, \textsc{nwchem} \cite{apra2020nwchem}, \textsc{pyscf} \cite{sun2018pyscf}, and \textsc{vasp} \cite{VASP642,kresse1993ab,kresse1996efficient}, and compare them with r$^2$SCAN and LAK, as well as LSDA, PBE, mSCAN, and two deorbitalized versions of r$^2$SCAN, r$^2$SCAN-L \cite{mejia2020meta} and OFR2 \cite{kaplan2022laplacian}. Spin-balanced DFAs make additive corrections to their established parent functionals that are implemented straightforwardly.
%, although \textcolor{red}{some codes may require spin-resolved ingredients, that are unavailable in the correlation functionals here.}
We use fixed geometries throughout to isolate the effect of spin balance on the magnetic properties, without conflating it with structural relaxation effects. For detailed computational settings, refer to the Supplemental Material \cite{supplemental}.

% Beginning of Results section

Table \ref{TM moments} shows the well-established overestimation of spin-moments with r$^2$SCAN in magnetic transition metals, as well as its spurious magnetization in nonmagnetic transition metals.
%\sout{Fe, Co, and Ni, as well as the more general issue of spurious magnetization in the nonmagnetic metals V and Pd \sout{with semilocal DFAs}}.
As expected from LAK's more pronounced dependence on the kinetic energy density, LAK generally overestimates the magnetic moments of metals more than r$^2$SCAN. In contrast, the spin-balanced DFAs sb-r$^2$SCAN and sb-LAK yield magnetic moments similar to PBE and close to the experimental range. In addition, sb-r$^2$SCAN and sb-LAK predict the Fe phase transition pressure in much better agreement with the experimental range, see Tab.~\ref{Fe tranistion pressure}. %\tl{The reason I mentioned the values for OFR2 and r2SCAN-L is that they are not in the table (for reasons of space). Thus, to make this an advantage of sb-DFAs, we would have to mentino them in some way. But maybe your way of just mentioning the positive result of sb-DFAs and not discussing the others is more polite and thus better :-)} \rohan{I think interested readers would go to the SM. Also, I agree that we should not appear to attack the authors of previous efforts.}
%Notably, deorbitalized r2SCAN overestimates the transition pressure (r2SCAN-L: 50.4 GPa, OFR2: 30.6 GPa), whereas mSCAN predicts a nonmagnetic ground state of Fe. \textcolor{red}{We might want to reduce the Fe phase pressure discussion to a line to put it within the 5 page limit. Readers can find the numbers in the table.}
%and the deorbitalized versions of r$^2$SCAN (r$^2$SCAN-L \cite{mejia2020meta} and OFR2 \cite{kaplan2022laplacian}).

Remarkably, in contrast to most density functionals, sb-LAK correctly recovers the experimentally observed nonmagnetic ground state of Pd.
%A key result of this study is that restoring xc spin balance in sb-LAK and sb-r$^2$SCAN correctly predicts the nonmagnetic ground state for Pd.
Pd is a particularly challenging system because the spin susceptibility of spin-unpolarized Pd is close to diverging, as demonstrated for LSDA in Fig.~2.7 of Ref.~\onlinecite{Martin_2004}.
To the knowledge of the authors, LSDA and mSCAN (see footnote \footnote{\label{fn:mSCAN Pd}We were not able to reproduce a vanishing magnetic moment of Pd with mSCAN, as reported in Ref.~\onlinecite{desmarais2025meta} for the \textsc{crystal} code, using \textsc{vasp}. With very tight settings (ENcut=1000 eV, EDIFF= 1.0E-08 eV, and either a Gaussian smearing of 0.01 eV or a Fermi-Dirac smearing of 0.0001 eV, the latter of which was used in Ref.~\onlinecite{desmarais2025meta}) and a k-grid of 31x31x31, as reported in Ref.~\onlinecite{desmarais2025meta}, we obtain a magnetic moment of 0.18 $\mu_\mathrm{B}$. Since Pd is close to a Stoner instability, it can be quite sensitive with respect to the k-grid. However, even with a k-grid of 101x101x101, the magnetic moment of mSCAN remained small but finite. We provide \ch{Pd} magnetic moments with different k-grid sizes in Tab.~S6 in the Supplemental Material \cite{supplemental}.}) were previously the only DFAs reported to predict a vanishing or almost vanishing moment for Pd \cite{tran2020shortcomings,desmarais2025meta}, whereas other DFAs, including hybrid functionals \cite{tran2012application}, predict a magnetic ground state. However, only sb-LAK also predicts a positive Fe transition pressure, see Tab.~\ref{Fe tranistion pressure}.
%We consider this an important achievement of the xc spin balance construction principle.
%This underscores the importance and predictive power of the xc spin balance as a construction principle.

%TL Figure instead of Table?
\begin{comment}
\begin{figure}[htb]
    \centering
    \includegraphics[width=\linewidth]{Figures/TMs.pdf}
    \caption{TODO!!!!!!!
    Magnetic (spin-)moments of transition metals in $\mathrm{\mu_{B}}$. Experimental geometries and spin-moments taken from Ref.~\onlinecite{tran2020shortcomings}.} 
        \label{figSI:magentic correction}
\end{figure}
\end{comment}

\begin{table}[htb]
\caption{Magnetic (spin-)moments of transition metals in $\mathrm{\mu_{B}}$. Experimental geometries and spin-moments taken from Ref.~\onlinecite{tran2020shortcomings}.
%\tl{
%\\Which do you prefer, sb-DFA or sb-DFA (spin-balanced DFA)?}
} 
%\rohan{I think sb-DFAs make more sense.}
%\\
\begin{ruledtabular}
\label{TM moments}
\begin{tabular}{ l c c c| c c}
  &  Fe & Co & Ni & V & Pd \\
\colrule
LSDA & 2.17 & 1.57 & 0.59 & 0.00 & \underline{0.00} \\
PBE & 2.21 & 1.63 & 0.65 & 0.00 & 0.25 \\
r$^{2}$SCAN-L & 2.29 &  1.66 & 0.68 & 0.05 & 0.38 \\
OFR2 & 2.24 & 1.66 & 0.68 & 0.01 & 0.30 \\
mSCAN & 2.14 & 1.62 & 0.66 & 0.00 & 0.13 \\
\colrule
r$^{2}$SCAN & 2.65 &  1.78 & 0.76 & 0.21 & 0.43 \\
%sb-r$^{2}$SCAN old& 2.24 & 1.60 & 0.60 & 0.00 & \underline{0.00} \\
%mcPBE-r$^{2}$SCAN old& 2.19 & 1.61 & 0.63 & 0.00 & \underline{0.00} \\
sb-r$^{2}$SCAN & 2.26 & 1.63 & 0.65 & 0.00 & 0.10 \\
\colrule
LAK & 2.68 & 1.81 & 0.82 & 0.68 & 0.41 \\
%sb-LAK old& 2.17 & 1.56 & 0.58 & 0.00 & \underline{0.00} \\
%mcPBE-LAK old& 2.11 & 1.57 & 0.60 & 0.00 & \underline{0.00} \\
sb-LAK & 2.20 & 1.63 & 0.65 & 0.00 & \underline{0.00} \\
\colrule
Expt. & 1.98-2.08 & 1.52-1.62 & 0.52-0.55 & 0.00 & 0.00 \\
\end{tabular}
\end{ruledtabular}
\end{table}

\begin{table}[htb]
\caption{Calculated $\alpha \rightarrow \varepsilon$ (ferromagnetic bcc $\rightarrow$ nonmagnetic hcp) transition pressures of Fe in GPa. The experimental range is taken from Ref.~\citenum{dewaele2015mechanism}.}
\begin{ruledtabular}
\label{Fe tranistion pressure}
%\begin{tabular}{ c c| c c c| c c c| c c c| c}
% LSDA & PBE & r$^{2}$SCAN-L & OFR2 & mSCAN & r$^{2}$SCAN & sb-r$^{2}$SCAN & mc@$\Delta_\mx^\mathrm{PBE}$-r$^{2}$SCAN & LAK  & sb-LAK & mc@$\Delta_\mx^\mathrm{PBE}$-LAK & Expt. \\
%\colrule
% ? & 11.8 & 50.4 & 30.6 & ? & 89.81 & ? & -1.0 & ? & ? & ? & 13.5 \\
\begin{tabular}{ c c| c c| c c| c}
 LSDA & mSCAN & r$^{2}$SCAN & sb-r$^{2}$SCAN & LAK & sb-LAK & Expt. \\
\colrule
 -27 & -17 & 90 & 9 & 164 & 18 & 13--15 \\
\end{tabular}
\end{ruledtabular}
\end{table}

%TMO moments without CuO
\begin{comment}
\begin{table}[htb]
\caption{Magnetic moments in $\mu_B$ of AFM Mott insulators. Experimental geometries and spin-moments from Ref.~\onlinecite{tran2020shortcomings} with orbital contributions removed \cite{desmarais2025meta}.}
\begin{ruledtabular}
\label{TMO moments}
\begin{tabular}{ l c c c c }
  & MnO &  FeO & CoO & NiO \\
\colrule
LSDA  & 4.25 & 3.36 & 2.33 &  1.17 \\
PBE  & 4.33 & 3.45 & 2.43 &  1.37 \\
\colrule
r$^{2}$SCAN-L  & 4.41 & 3.49 & 2.52 & 1.52 \\
OFR2  & 4.38 & 3.48 & 2.50 & 1.48 \\
mSCAN  & 4.34 & 3.44 & 2.43 & 1.42 \\
\colrule
r$^{2}$SCAN & 4.46 & 3.57 & 2.59 & 1.58 \\
sb-r$^{2}$SCAN & 4.46 & 3.56 & 2.56 & 1.52 \\
LAK  & 4.46 & 3.58 & 2.61 & 1.61 \\
sb-LAK & 4.48 & 3.57 & 2.57 & 1.53 \\
\colrule
Expt. & 4.58 & 2.32-4.00 & 1.75-2.98 & 1.45-1.90 \\
\end{tabular}
\end{ruledtabular}
\end{table}
\end{comment}

\begin{table}[htb]
\caption{Magnetic moments of antiferromagnetic (AFM) transition-metal oxides in $\mu_B$. Experimental geometries and spin-moments taken from Ref.~\onlinecite{tran2020shortcomings} with orbital contributions removed \cite{desmarais2025meta}.}
\begin{ruledtabular}
\label{TMO moments}
\begin{tabular}{ l c c c c c }
  & MnO & FeO & CoO & NiO & CuO\\
\colrule
%LSDA  & 4.25 & 3.36 & 2.33 &  1.17 & 0.00 \\
PBE  & 4.33 & 3.45 & 2.43 &  1.37 & 0.00 \\
r$^{2}$SCAN-L  & 4.41 & 3.49 & 2.52 & 1.52 & 0.51 \\
OFR2  & 4.38 & 3.48 & 2.50 & 1.48 & 0.46 \\
mSCAN  & 4.34 & 3.44 & 2.43 & 1.42 & 0.42 \\
\colrule
r$^{2}$SCAN & 4.46 & 3.57 & 2.58 & 1.58 & 0.57 \\
%sb-r$^{2}$SCAN old& 4.46 & 3.56 & 2.56 & 1.52 & 0.00\\
%mcPBE-r$^{2}$SCAN old& 4.47 & 3.56 & 2.56 & 1.53 & 0.33 \\
sb-r$^{2}$SCAN & 4.47 & 3.56 & 2.56 & 1.53 & 0.42 \\
\colrule
LAK  & 4.46 & 3.58 & 2.60 & 1.61 & 0.63 \\
%sb-LAK old& 4.48 & 3.57 & 2.57 & 1.53 & 0.00 \\
%mcPBE-LAK old& 4.47 & 3.56 & 2.56 & 1.55 & 0.36 \\
sb-LAK & 4.46 & 3.56 & 2.57 & 1.55 & 0.47 \\
\colrule
Expt. & 4.58 & 2.32-4.00 & 1.75-2.98 & 1.45-1.90 & 0.65 \\
\end{tabular}
\end{ruledtabular}
\end{table}

Tables \ref{TMO moments} and \ref{TMO BG} show the magnetic moments and band gaps of transition-metal oxides, respectively. For the antiferromagnetic Mott insulators \ch{MnO}, \ch{FeO}, and \ch{CoO}, the spin-balanced DFAs largely preserve the moments and gaps of the respective parent functional. It is interesting to note that the band gap of \ch{FeO} even increases. For \ch{NiO}, the magnetic moment and band gap of the sb-DFAs are smaller than those of the respective parent functional, yet the band gaps remain larger and closer to experiment than those obtained with PBE, mSCAN, and deorbitalized r$^2$SCAN.

This trend persists in \ch{CuO}, which exhibits more pronounced charge-transfer character \cite{zaanen1985band}, and for which the sb-DFAs yield magnetic moments similar to mSCAN and deorbitalized r$^2$SCAN. Although the  magnetic moments of their parent functionals are closer to experiment, the sb-DFAs also correctly predict the AFM ground state. However, sb-r$^2$SCAN -- like PBE and mSCAN -- does not stabilize a band gap, while sb-LAK yields only a very small gap. Although perhaps unpleasant from a practical point of view, the smaller band gaps of sb-r$^2$SCAN and sb-LAK for \ch{CuO} are in line with their overall performance for transition metal oxides and better reflect the expectation that self-interaction errors limit the accuracy of semilocal DFAs in transition metal oxides \cite{gopidi2026reducing}.

Importantly, by retaining the dependence on $\tau$, sb-LAK and sb-r$^2$SCAN remain ultranonlocal \cite{aschebrock2019ultranonlocality,aschebrock2023exact}: While Kohn-Sham approximations without a derivative discontinuity are expected to underestimate band gaps, more can be expected of generalized Kohn-Sham approximations such as ultranonlocal meta-GGAs \cite{seidl1996generalized,perdew2017understanding,lebeda2023right}. We mention in passing that by recovering the parent functional in the spin-unpolarized limit, sb-LAK and sb-r$^2$SCAN recover the favorable performance of their parent functionals for band gaps \cite{lebeda2024balancing} and lattice constants \cite{furness2020accurate} in spin-unpolarized systems by design. 
In spin-polarized metallic systems, the magnetism correction further delocalizes the valence electrons, suggesting reduced lattice constants, as observed with mSCAN \cite{desmarais2025meta}, and thus further reduced magnetic moments at relaxed geometries.

%Importantly, by retaining the dependence on $\tau$, sb-LAK and sb-r$^2$SCAN remain ultranonlocal \cite{aschebrock2019ultranonlocality,aschebrock2023exact} and can maintain the accuracy for band gaps \cite{lebeda2023right,lebeda2024balancing}. While Kohn-Sham approximations without a derivative discontinuity are expected to underestimate band gaps, more can be expected of generalized Kohn-Sham approximations, such as $\tau$-dependent meta-GGAs \cite{seidl1996generalized,perdew2017understanding,lebeda2023right}.
%This is evident in Tab.~III: For \ch{NiO}, both the magnetic moment and band gap of the sb-DFAs are smaller than those of the respective parent functional, yet remain larger and closer to experiment than those obtained with LSDA, PBE, mSCAN, and deorbitalized r$^2$SCAN. Since sb-r$^2$SCAN and sb-LAK predict a nonmagnetic ground state for \ch{CuO}, the corresponding band gap vanishes.

\begin{table}[tb]
\caption{Bandgaps of antiferromagnetic transition-metal oxides in eV. Experimental geometries taken from Ref.~\onlinecite{tran2020shortcomings} and experimental band gaps from Refs.~\onlinecite{gillen2013accurate,tran2017importance,ghijsen1988electronic}.}
\begin{ruledtabular}
\label{TMO BG}
\begin{tabular}{ l c c c c c }
   & MnO & FeO & CoO & NiO & CuO \\
\colrule
%LSDA  & 0.73 & 0.00 & 0.00 & 0.41 & 0.00 \\
PBE  & 0.88 & 0.00 & 0.00 & 0.99 & 0.00 \\
r$^{2}$SCAN-L  & 1.27 & 0.28 & 0.48 & 1.82 & 0.22 \\
OFR2  & 0.92 & 0.22 & 0.31 & 1.57 & 0.03 \\
mSCAN  & 1.17 & 0.01 & 0.21 & 1.32 & 0.00 \\
\colrule
r$^{2}$SCAN  & 1.64 & 0.49 & 0.75 & 2.42 & 0.51 \\
%sb-r$^{2}$SCAN old& 1.67 & 0.55 &  0.70 & 1.96 & 0.00 \\
%mcPBE-r$^{2}$SCAN old& 1.69 & 0.64 &  0.74 & 2.01 & 0.00 \\
sb-r$^{2}$SCAN & 1.68 & 0.59 & 0.70 & 2.02 & 0.00 \\
\colrule
LAK  & 1.91 & 0.54 & 0.90 & 2.84 & 0.83 \\
%sb-LAK old& 1.89 & 0.72 & 0.90 & 2.03 & 0.00 \\
%mcPBE-LAK old& 1.89 & 0.87 & 0.97 & 2.15 & 0.00 \\
sb-LAK & 1.87 & 0.79 & 0.91 & 2.20 & 0.04 \\
\colrule
Expt. & 3.9\hphantom{0} & 2.4\hphantom{0} & 2.5\hphantom{0} & 4.3\hphantom{0} & 1.4\hphantom{0} \\
\end{tabular}
\end{ruledtabular}
\end{table}

% TMO band gaps without CuO
\begin{comment}
\begin{table}[htb]
\caption{Bandgaps in eV of AFM Mott insulators. Experimental geometries from Ref.~\onlinecite{tran2020shortcomings}. Experimental band gaps from Refs.~\onlinecite{gillen2013accurate,tran2017importance}.}
\begin{ruledtabular}
\label{TMO BG}
\begin{tabular}{ l c c c c }
 & MnO &  FeO & CoO & NiO \\
\colrule
LSDA  & 0.73 & 0.00 & 0.00 & 0.41 \\
PBE  & 0.88 & 0.00 & 0.00 & 0.99 \\
\colrule
r$^{2}$SCAN-L  & 1.27 & 0.28 & 0.48 & 1.82 \\
OFR2  & 0.92 & 0.22 & 0.31 & 1.57 \\
mSCAN  & 1.17 & 0.01 & 0.21 & 1.32 \\
\colrule
r$^{2}$SCAN  & 1.64 & 0.49 & 0.87 & 2.42 \\
sb-r$^{2}$SCAN & 1.67 & 0.55 &  0.70 & 1.96 \\
LAK  & 1.91 & 0.54 & 1.02 & 2.84 \\
sb-LAK & 1.89 & 0.72 & 0.90 & 2.03 \\
\colrule
Expt. & 4.3\hphantom{0} & 2.4\hphantom{0} & 2.5\hphantom{0} & 3.7\hphantom{0} \\
\end{tabular}
\end{ruledtabular}
\end{table}
\end{comment}

Having established the performance of the spin-balanced meta-GGAs for solids, we next assess their performance for molecular properties. As a comprehensive test, we benchmark sb-r$^2$SCAN and sb-LAK on the GMTKN55 database \cite{goerigk2017look}. Tab.~\ref{GMTKN55} shows the weighted mean absolute deviation (WTMAD) on GMTKN55 obtained with the WTMAD-1, WTMAD-2, and WTMAD-4 \cite{bryenton2026wtmad} weighting schemes. 
%WTMAD-4 was recently proposed to ensure that each of GMTKN55's subset are treated fairly \cite{bryenton2026wtmad}. 

Because most GMTKN55 subsets contain only spin-unpolarized systems, we additionally consider the 13 subsets containing at least one spin-polarized system and evaluate their WTMAD-2. Remarkably, for these 13 subsets, imposing spin balance reduces the WTMAD-2 by about 15\% or 1 kcal/mol relative to the respective parent functional. Consequently, imposing spin balance reduces the WTMAD of the full database for all three weighting schemes.
%\textcolor{red}{considered} \tl{I don't think considered is required here. Unless one only weights atomization energies, any WTMAD will be reduced}.

Because sb-DFAs reduce to their parent functional for spin-unpolarized systems, dispersion corrections developed for the parent functional can be readily combined with its magnetically corrected counterpart.
For example, sb-r$^2$SCAN+D4, using the D4 parameters \cite{caldeweyher2019generally} optimized for r$^2$SCAN \cite{ehlert2021r2scan}, yields a systematic improvement over r$^2$SCAN+D4 comparable to that of sb-r$^2$SCAN over r$^2$SCAN, see Tab.~\ref{GMTKN55}.

For a more detailed analysis, Tab.~\ref{GMTKN55 subsets} compares the mean absolute deviation for selected GMTKN55 subsets covering atomization energies (W4-11), barrier heights (BH76), ionization potentials (G21IP), electron affinities (G21EA), and self-interaction error (SIE4x4). Detailed results for the GMTKN55 database and computational details are provided in the Supplemental Material \cite{supplemental}. 

Strikingly, sb-LAK and sb-r$^2$SCAN yield the lowest and second-lowest mean absolute deviations, respectively, among all considered DFAs in every category except atomization energies. This is consistent with earlier findings that atomization energy errors of DFAs do not correlate with other errors of DFAs \cite{perdew2016density}. Taken together, these results show that sb-LAK and sb-r$^2$SCAN generally improve upon LAK and r$^2$SCAN for open-shell and magnetic properties across molecules and materials.

This improvement is closely related to
%the construction principle of
xc spin balance. Previous approaches that addressed the overmagnetization problem in meta-GGAs, such as mSCAN and deorbitalization, reduced magnetic moments in metals by limiting or eliminating the $\tau$ dependence. Consequently, they could no longer identify one-electron regions, resulting in significant self-interaction errors. In contrast, restoring xc spin balance in sb-r$^2$SCAN and sb-LAK reduces the self-interaction error of the parent functionals \emph{and} improves the description of magnetism.

\begin{table}[htb]
\caption{Weighted mean absolute deviations (WTMAD) for the GMTKN55 database \cite{goerigk2017look,bryenton2026wtmad} in kcal/mol. Spin denotes the WTMAD-2 for those subsets that contain spin-polarized systems.} %\rohan{Are the spin- and total-WTMAD-2 values for r2SCAN+D4 reversed? \tl{No. I checked this, it's correct. D4 corrects mostly unpolarized systems. Note also that the difference r2SCAN to sb-r2SCAN and r2SCAN-D4 to sb-r2SCAN-D4 is consistent.}}
%\rohan{Thanks for confirming this!}
\begin{ruledtabular}
\label{GMTKN55}
\begin{tabular}{l c c c c}
 & WTMAD-1 & \multicolumn{2}{c}{WTMAD-2} & WTMAD-4 \\
 & & Spin & Total & \\
\colrule
%PBE & 7.81 & 10.96 & 13.80 & 14.42 \\
r$^2$SCAN & 5.08 & 7.57 & 8.45 & 9.26 \\
%sb-r$^2$SCAN 666 & 4.99 & 7.01 & 8.27 & 9.15 \\
%sb-r$^2$SCAN cv 100 & 4.95 & 6.41 & 8.08 & 9.01 \\
%sb-r$^2$SCAN old& 4.94 & 6.38 & 8.07 & 9.00 \\
%mcPBE-r$^2$SCAN old& 4.95 & 6.56 & 8.13 & 9.02 \\
sb-r$^2$SCAN & 4.95 & 6.62 & 8.14 & 9.03 \\
\colrule
r$^2$SCAN+D4 & 4.27 & 7.59 & 7.25 & 7.40 \\
%sb-r$^2$SCAN 666 +D4 & 4.21 & 7.10 & 7.09 & 7.35 \\
sb-r$^2$SCAN+D4 & 4.17 & 6.70 & 6.97 & 7.21 \\
\colrule
LAK & 4.40 & 6.96 & 7.73 & 7.73 \\
%sb-LAK 666 & 4.24 & 5.93 & 7.40 & 7.32 \\
%sb-LAK old& 4.23 & 5.76 & 7.35 & 7.31 \\
%mcPBE-LAK old& 4.22 & 5.82 & 7.37 & 7.30 \\
sb-LAK & 4.23 & 5.91 & 7.40 & 7.31 \\
\end{tabular}
\end{ruledtabular}
\end{table}

\begin{table}[htb]
\caption{Mean absolute deviation in kcal/mol of various DFAs for selected subsets of GMTKN55 (see text). All calculations except for r$^{2}$SCAN-L are performed in \textsc{adf} \cite{adf2023.1mod,ADF_general}.
$^a$r$^{2}$SCAN-L calculations are performed in \textsc{nwchem} \cite{apra2020nwchem} because Laplacian- dependent meta-GGAs are not available in \textsc{adf}.}
\begin{ruledtabular}
\label{GMTKN55 subsets}
\begin{tabular}{ l c c c c c}
  &  W4-11 & BH76 & G21IP & G21EA & SIE4x4 \\
\colrule
PBE & 14.67 & 8.89 & 3.78 & 3.26 & 23.17 \\
mSCAN & 78.27 & 9.35 & 6.77 & 6.93 & 23.32 \\
r$^{2}$SCAN-L$^a$ & 6.03 &  9.31 & 5.71 & 3.68 & 19.57\\
%sb-r$^{2}$SCAN 666 & 9.52 &  6.20 & 3.21 & 1.97 & 17.52 \\
%sb-r$^{2}$SCAN cv 100 & 6.67 & 5.88  & 3.29 & 2.08 & 16.72 \\
\colrule
r$^{2}$SCAN & 3.73 &  6.95 & 4.69 & 3.56 & 17.90\\
sb-r$^{2}$SCAN & 6.32 & 6.10  & 3.49 & 2.25 & 16.98 \\
\colrule
LAK & 4.16 & 6.25 & 5.02 & 3.48 & 17.29 \\
%sb-LAK & 6.91 & 5.37 & 3.34 & 1.73 & 16.66 \\
sb-LAK & 6.72 & 5.37 & 3.31 & 1.67 & 16.28 \\
\end{tabular}
\end{ruledtabular}
\end{table}

%\sout{While remaining within the standard meta-GGA framework and incurring no additional computational cost, we view the sb-DFAs to be a significant step beyond PBE, SCAN, and r$^2$SCAN. sb-LAK and sb-r$^2$SCAN combine an (ultra-)nonlocal exchange part that captures the derivative discontinuity and enables an accurate description of band gaps \cite{lebeda2024balancing} with a correlation functional that captures noncovalent interactions near equilibrium \cite{lebeda2025meta} and balances the spin dependence of the nonlocal exchange when required. The latter makes the magnetism-corrected correlation functionals substantially different from existing semilocal correlation functionals and opens the door to a unified description of metals, insulators, and molecules.}

While remaining within the standard meta-GGA framework and incurring no additional computational cost, the sb-meta-GGAs provide a significant step towards combining an (ultra-)nonlocal exchange part that captures a part of the derivative discontinuity of the exact ungeneralized Kohn-Sham exchange-correlation functional and enables accurate band gaps with a correlation functional that balances the spin dependence of the nonlocal exchange when required. The latter makes the spin-balanced correlation functionals substantially different from existing semilocal correlation functionals and opens the door to a unified description of metals, insulators, and molecules.

Beyond meta-GGAs, we anticipate that the construction principle of xc spin balance may also benefit the development of hybrid and self-interaction corrected functionals. A related challenge is the long-standing tradeoff between accurate energetics and accurate eigenvalues: increasing the admixture of exact exchange can improve eigenvalue gaps at the expense of binding energies  \cite{schmidt2014self,brutting2024combining}.
%Similarly, self-interaction corrections often need to be scaled down to achieve accurate energetics, which in turn reduces their accuracy for eigenvalue gaps \cite{vydrov2006scaling,schmidt2014self,zope2019step}. 
Similarly, self-interaction corrections are often scaled down to improve binding energies, reflecting the tendency of the full correction to overcorrect in many-electron systems \cite{vydrov2006scaling,schmidt2014self,zope2019step,shahi2026local}.
Spin balance may provide a route to mitigating this tradeoff: For the meta-GGAs considered here, imposing xc spin balance leads to stronger bonds while leaving eigenvalue gaps largely unchanged.
%\tl{Moreover, reported magnetic moments for the screened hybrid HSE06 \cite{fu2019density} are close to those of LAK, suggesting spin balance may fix them.}
Moreover, the magnetic moments of Fe and Ni reported for the screened hybrid HSE06 \cite{fu2019density} are close to those of LAK, whereas sb-LAK yields moments close to experiment.
Finally, xc spin balance may provide a first-principles basis for designing improved delocalization error corrections in advanced hybrid functionals \cite{furst2023range}.

In summary, we established spin balance between exchange and correlation as a construction principle for accurate magnetism in DFT, and provide a framework for restoring this in \mbox{(ultra-)}nonlocal DFAs. Applied to the meta-GGAs r$^2$SCAN and LAK, we obtain a generally improved description of spin polarization in molecules and materials, while retaining the accuracy, transferability, and computational efficiency of the parent functional, without incurring any additional computational cost.

\begin{acknowledgments}
    $Acknowledgments$--T.L. acknowledges support from the Alexander von Humboldt Foundation through a Feodor Lynen Research Fellowship. The work of R.M. and J.P.P. was supported by the National Science Foundation under Grant No.~DMR-2426275, and the work of J.S. and J.P.P. by the National Science Foundation under Grant No.~CHE-CTMC-2533416. The work of C.S. and J.P.P. was supported by the Department of Energy Office of Basic Energy Sciences under Grant No.~DE-SC0018331.
    T.L. acknowledges computational resources provided by the Cambridge Service for Data Driven Discovery (CSD3) operated by the University of Cambridge Research Computing Service (www.csd3.cam.ac.uk), provided by Dell EMC and Intel using Tier-2 funding from the Engineering and Physical Sciences Research Council (capital grant EP/T022159/1), and DiRAC funding from the Science and Technology Facilities Council (www.dirac.ac.uk). T.L. further acknowledges HPC resources provided by the Bayreuth Centre for High Performance Computing on the festus cluster, funded by the German Research Foundation (DFG)-523317330. R.M., C.S., and J.P.P. acknowledge the high-performance computing (HPC) resources and services provided by Information Technology at Tulane University, New Orleans, Louisiana, USA.

\end{acknowledgments}

T.L., R.M., and J.P.P. conceptualized the work. T.L. and R.M. performed the research, wrote the required routines, ran the calculations, and analyzed the results. C.S. performed the r$^2$SCAN-L calculations in NWChem and computed the Fe phase transition pressures.
%\sout{and validated the PySCF implementation} \tl{I would not mention this here, since we do not use the PySCF implementation}. 
T.L. and R.M. wrote the manuscript. All authors discussed the final version.

%\tl{JPP: Possible referees might include Peter Blaha, Georg Kresse, Sam Trickey, Kristin Persson.}

%\tl{TL: Possible referees might further include Fabien Tran, Antonio Cancio, and Silvana Botti. Maybe also Gus Scuseria and Martin Kaupp (for the outlook on Hybrids). Not sure if Stefano Pittalis would be sensible or not.}

\bibliography{bibliography.bib}

\end{document}